%% file: sigconf.tex
\documentclass[sigconf,nonacm]{acmart}

\usepackage{booktabs}
\usepackage{amsmath}
\usepackage{float}
\usepackage{balance}
\usepackage{tikz}
\usetikzlibrary{arrows.meta,positioning,fit,backgrounds}

\title{Understanding the Effectiveness and Limitations of
Resource-Aware Routing in LLM Serving}

\author{Srinivasan Subramanian} 
\email{ssubram7@students.kennesaw.edu} \affiliation{%
\institution{Kennesaw State University}   
\city{Marietta}   
\state{Georgia}   
\country{USA} 
}

\begin{document}

\begin{abstract}

The effectiveness of a routing decision in distributed LLM serving depends on the availability of cached context and the inference load at each serving instance. However, external resource pressure can affect inference performance independently of these routing metrics.  We develop PressureCache, an experimental framework that integrates external resource pressure with KV-cache locality and inference load. Through four controlled studies comprising 320 runs and 169,908 requests, we characterize routing effectiveness across contention detection, routing response, and latency improvement. We examine these dimensions alongside execution variability using
policy-equivalent configurations under homogeneous resource conditions. External CPU pressure changes between 16.7\% and 30.0\% of routing decisions during contention,
but only one of the four primary comparisons satisfies the predefined latency improvement criteria. Independent executions of equivalent routing policies exhibit relative within-seed P95 latency standard deviations of 3.6\% for Qwen2.5-7B and 12.5\% for Mistral-7B. Our analysis characterizes the relationship between resource measurements, routing behavior, and serving performance, and examines the statistical resolution required to establish dependable latency improvements. These results indicate that evaluating resource-aware routing requires accounting for execution variability in addition to measuring contention, routing response, and latency differences.
\end{abstract}

\maketitle

\section{Introduction}

Distributed large language model (LLM) serving requires routing decisions that account for both the computational requirements of incoming requests and the current state
of serving instances. Reusing previously computed context reduces prefill computation, while distributing requests across instances limits inference load and queueing delay.
Existing routing approaches therefore consider cache locality and inference load when selecting a serving instance~\cite{srivatsa2025preble,gao2025context,
yuan2026dualmap,llmd2026token,dynamo2026routing}.

The availability of computational resources introduces another dimension to this problem. External processes competing for CPU resources can delay inference execution
even when sufficient GPU resources are available and the required context is cached~\cite{chung2026cpuslowdowns,siavashi2026blink}. Such contention may not be directly reflected in application-level load measurements. Incorporating operating system resource measurements into routing decisions allows the router to account for
resource conditions beyond cache locality and inference load.

The effectiveness of resource-aware routing depends on the accuracy of contention measurements, their influence on routing decisions, and the impact of those decisions on serving performance. Detecting contention and redirecting requests do not necessarily establish a performance benefit. Each routing decision also influences the
subsequent distribution of cached context and inference load across serving instances.

Since cache locality and inference load depend on previous routing decisions and request completions, the performance of a routing policy depends on how these states evolve throughout its execution. Comparing routing policies using the same workload
controls differences in the offered workload but does not eliminate variability in execution timing and serving state. Evaluating the effectiveness of resource-aware routing therefore requires characterizing the variability in serving
performance when the routing policy itself remains unchanged.

We develop PressureCache, an experimental routing framework that integrates external resource pressure with cache locality and inference load to investigate
these relationships. PressureCache supports two approaches to inference load
estimation based on the number of in-flight requests and the outstanding uncached prefill workload. Resource pressure is incorporated through a bounded penalty and a calibrated gate that responds to sustained and uneven resource contention.

We investigate the following research questions:

\begin{enumerate}   

    \item To what extent do operating system resource
    measurements detect external CPU contention at individual serving instances?

    \item How does incorporating resource pressure
    influence routing decisions, KV-cache reuse, and
    serving latency?

    \item How does the effectiveness of resource-aware
    routing vary across model configurations and
    inference load estimation methods?

    \item What variability arises from independent
    executions of equivalent routing policies and what are its implications for evaluating serving-latency improvements?
    
\end{enumerate}

The contributions of this work are as follows:

\begin{itemize}
    \item A resource-aware routing framework that integrates operating system resource measurements with KV-cache locality and inference load, supporting load estimation based on in-flight requests and outstanding uncached prefill workload.

    \item We distinguish contention detection from routing effectiveness by examining how resource-informed routing decisions affect cache reuse, inference load, and serving latency across different model and routing configurations.

    \item We compare independent executions of equivalent routing policies to measure variations in request distribution, cache reuse, and tail latency. We examine how the magnitude and variability of latency differences affect statistical confirmation.
    
\end{itemize}

\section{Related Work}

\subsection{Large Language Model Serving and Cache Management}

Orca introduced iteration-level scheduling and selective batching to improve accelerator utilization during generation~\cite{yu2022orca}. vLLM introduced PagedAttention, which stores key-value cache blocks in noncontiguous memory to reduce fragmentation and redundant allocation~\cite{kwon2023pagedattention}. These systems established the batching and memory-management techniques used by the serving platforms.

Subsequent work focused on the interference between prompt processing and
token generation. Sarathi-Serve divides large prompt-processing
operations into smaller chunks so that they can be scheduled alongside
generation requests without causing extended delays
\cite{agrawal2024sarathi}. DistServe separates prompt processing and
token generation across different devices and provisions the two phases
independently~\cite{zhong2024distserve}. These systems improve
accelerator scheduling, but they do not decide between cache reuse and
host-level resource contention when routing requests across serving
instances.

\subsection{Reusing Previously Computed Context}

Prompt Cache demonstrated that reusable prompt modules can be stored and
reused across requests instead of recomputing their attention states
\cite{gim2024promptcache}. SGLang introduced RadixAttention, which
organizes reusable key-value states in a prefix tree and supports reuse
across structured language-model programs~\cite{zheng2024sglang}.
Mooncake extends context reuse to a distributed architecture in which
key-value states can be stored and transferred through a disaggregated
cache infrastructure~\cite{qin2025mooncake}. These systems show that the
cached context can reduce the cost, but the value of reuse depends on where the cached state is located.

\subsection{Distributed Cache-Aware Scheduling}

Preble's E2 scheduler reuses a cached prefix when the shared portion is longer than the remaining uncached portion of the request, and it assigns the request to the instance with the lowest prompt-aware load otherwise. Preble also detects load changes, moves requests from heavily loaded instances to lighter instances, and replicates frequently accessed prefixes when required~\cite{srivatsa2025preble}.

Gao et al.\ formulate context-cache placement and request scheduling as
a joint online optimization problem~\cite{gao2025context}. Their method
accounts for the relationship between cache allocation and distributed
request assignment. Llumnix addresses the dynamic load imbalance through
request/state migration between serving instances \cite{sun2024llumnix}.

DualMap maps a request to two candidate instances and selects between cache reuse and load based on the current state of the system and its service objectives~\cite{yuan2026dualmap}. CacheRoute constructs a periodic routing plan that assigns frequently reused prefixes to stable warm destinations while controlling the expected load. Its evaluation also identifies workloads in which the load imbalance created by affinity outweighs the recovered cache reuse \cite{cheng2026cacheroute}. Vesta separates key-value cache ownership from request execution and uses a queueing-based objective that accounts for backlog, reusable context, cache-transfer cost, and additional delay imposed on later requests~\cite{zou2026vesta}. Lodestar uses an online reward predictor using request features and scores candidate instances using the predictor and routes each request to the instance with the highest predicted reward~\cite{lim2026lodestar}.

Recent inference serving frameworks also account for the amount
of pending token computation instead of relying solely on
request counts. The llm-d inference scheduler combines prefix
affinity with token-aware load estimation and allows requests
to bypass cache affinity when an instance becomes
saturated~\cite{llmd2026token}. NVIDIA Dynamo estimates the routing
cost using KV-cache overlap, uncached prefill work, and active
decode load~\cite{dynamo2026routing}. These approaches account
for differences in computational demand across requests.
PressureCache extends this line of investigation by evaluating
external CPU pressure alongside prefix affinity and outstanding
prefill work.

\subsection{Host Resource Contention}

Sinan uses runtime observations and learned performance
models to allocate resources to latency-sensitive cloud
microservices~\cite{zhang2021sinan}. Linux Pressure Stall
Information measures the proportion of time that tasks
are delayed because CPU, memory, or input-output resources
are unavailable~\cite{linuxpsi}. These measurements can
expose contention that is not fully represented by
application-level load measurements.

Blink demonstrates that the host CPU remains on the
critical path of LLM inference despite the use of GPUs
for model computation~\cite{siavashi2026blink}.
Chung et al.~\cite{chung2026cpuslowdowns} characterize
CPU-induced slowdowns in multi-GPU LLM inference,
identifying delays in kernel dispatch, communication,
and tokenization as sources of GPU underutilization.

Cheng et al.~\cite{cheng2026cotail} investigate host-CPU
interference between LLM serving processes and co-located
CPU workloads. Their CoTail framework identifies
interference through measurements of serving-stage
latency and applies operating system protections to
mitigate its effects.

These studies establish the importance of host CPU
resources in LLM serving and investigate interference
through resource provisioning, operating system
protections, and inference engine optimization.
Our work investigates resource contention at the
request routing level, where serving instances have
different resource conditions, cached context, and
inference loads.

\subsection{Execution Variability and Performance Evaluation}

Kalibera and Jones~\cite{kalibera2013rigorous} investigate the statistical
requirements of experimental benchmarking and propose a methodology for determining the number of repetitions required at different levels of an experiment.
Maricq et al.~\cite{maricq2018taming} characterize performance variability across repeated executions
and nominally identical servers, demonstrating its
implications for reproducibility and quantitative
performance comparisons.

In prefix-cached LLM serving, performance also depends
on the relationship between cache residency, request
arrivals, and inference progress. Huang and Liu
\cite{huang2026bursts} demonstrate that temporary
workload bursts can produce persistent performance
degradation in prefix-cached agent serving. Their
results identify an interaction between serving latency,
the resident working set, and KV-cache eviction that
can sustain performance degradation after the original
workload disturbance has ended.

Our study examines execution variability in the context
of resource-aware replica routing. We compare independent executions of
equivalent routing policies under homogeneous resource conditions with matched request sequences. We examine differences in backend selection, cache reuse, and
tail latency, and investigate their implications for the statistical evaluation of resource-aware routing.

\section{Methodology}

\subsection{System Architecture}

\input{figure1_architecture.tex}

PressureCache operates as a routing layer between the
workload generator and two independent vLLM serving
instances. Each instance runs within an Apptainer
container with a dedicated GPU and an assigned set of
CPU cores. Slurm manages resource allocation and process
execution. Each serving instance maintains its own
KV cache.

Figure~\ref{fig:architecture} shows the system architecture.
The system consists of five components:

\begin{enumerate}
    \item \textbf{Workload Generator:} Generates requests
    containing reusable prompt prefixes and request-specific
    suffixes. Controls request arrival times, prefix
    selection, and generation length.

    \item \textbf{Request Router:} Maintains an estimate
    of cache residency, tracks inference load, and selects
    a serving instance using the available routing
    information.

    \item \textbf{Serving Instances:} Process requests
    through vLLM and independently manage KV-cache
    allocation, prefill, and decoding.

    \item \textbf{Resource Monitor:} Collects operating
    system resource measurements and inference metrics
    from each serving instance.

    \item \textbf{Contention Generator:} Introduces
    external resource contention on a selected serving
    instance without modifying the inference workload.
\end{enumerate}

When a request arrives, the router estimates the
computation required at each serving instance based on
the available cached context and outstanding inference
load. The resource monitor provides additional information
about the resource conditions of each instance.
Measurements are collected asynchronously at two-second
intervals.

The router assigns each request to one serving instance
before inference begins. Requests are not migrated
between instances during execution. The router updates
its load estimates and cache residency information as
requests arrive and complete.

All routing policies use the same serving architecture
and resource allocation. The routing function determines
which information is used for instance selection and
how that information affects the selection.

\subsection{KV-Cache Locality Estimation}

Each serving instance maintains its KV cache independently
within vLLM. Since the router does not have direct access
to individual cache entries, PressureCache maintains a
separate prefix ledger for each instance. Each entry
contains a prefix identifier and its length in tokens.

The ledger capacity is derived from the configured
KV-cache capacity of the serving instance:

\begin{equation}
K_j^{\mathrm{ledger}} =
\left\lfloor \rho B_j S_b \right\rfloor,
\end{equation}

where $B_j$ is the number of allocated KV-cache blocks,
$S_b$ is the number of tokens per block, and $\rho$
is the fraction of cache capacity assigned to the ledger.
We use $S_b=16$ and $\rho=0.85$.

The ledger is updated after each successful request
completion. When its token capacity is exceeded, entries
are removed using a least recently used (LRU) policy.

The router uses the ledger to estimate whether a reusable
prefix is available at a serving instance. Since ledger
updates and eviction do not directly follow the internal
cache operations of vLLM, the predicted cache residency
may differ from the actual cache state. During evaluation,
actual cache reuse is measured using the cached-token
counts reported by vLLM.

\subsection{Resource Pressure Estimation}

High resource utilization does not necessarily indicate
external contention. A serving instance may exhibit high
CPU utilization while processing its own inference workload.
Using total CPU utilization as a routing signal may
therefore penalize an instance for its inference activity.

PressureCache estimates external CPU activity by separating
the CPU time consumed by the serving process from the
total CPU activity on its assigned cores.

Let $\mathcal{C}_j$ denote the set of CPU cores assigned
to serving instance $j$. The average CPU utilization
over a sampling interval is

\begin{equation}
U_j^{\mathrm{set}}(t) =
\frac{1}{|\mathcal{C}_j|}
\sum_{c \in \mathcal{C}_j}
\frac{\Delta T_c^{\mathrm{busy}}}
     {\Delta T_c^{\mathrm{total}}},
\end{equation}

where $\Delta T_c^{\mathrm{busy}}$ is the time spent
executing processes on core $c$ and
$\Delta T_c^{\mathrm{total}}$ is the total elapsed CPU
time. Both quantities are obtained from the operating
system CPU time counters.

The CPU utilization attributable to the serving process
and its descendants is

\begin{equation}
U_j^{\mathrm{infer}}(t) =
\operatorname{clip}_{[0,1]}
\left(
\frac{\Delta T_j^{\mathrm{process}}}
     {|\mathcal{C}_j|\Delta t}
\right),
\end{equation}

where $\Delta T_j^{\mathrm{process}}$ is the sum of user
and system CPU time consumed by the serving process tree
during the sampling interval $\Delta t$.

The external CPU activity is estimated as

\begin{equation}
E_j^{\mathrm{CPU}}(t) =
\operatorname{clip}_{[0,1]}
\left(
U_j^{\mathrm{set}}(t) -
U_j^{\mathrm{infer}}(t)
\right).
\end{equation}

This value estimates the fraction of assigned CPU capacity
used by processes outside the serving process tree.
It measures external CPU activity rather than the time
for which inference execution is delayed.

The resource pressure score combines available normalized
resource measurements through a weighted average:

\begin{equation}
P_j(t)=
\frac{\sum_{k\in\mathcal{A}_j}w_k x_{j,k}(t)}
     {\sum_{k\in\mathcal{A}_j}w_k},
\end{equation}

where $x_{j,k}(t)\in[0,1]$ is resource measurement $k$,
$w_k$ is its weight, and $\mathcal{A}_j$ contains the
available measurements with positive weights.
When $\mathcal{A}_j=\emptyset$, $P_j(t)=0$.

External memory activity is estimated by subtracting
the anonymous memory usage of the serving process
tree from the cgroup anonymous memory usage and
normalizing by the cgroup memory limit. External GPU
activity is estimated from the streaming multiprocessor
utilization of processes outside the serving process
tree. Both estimates are bounded between zero and one.

External CPU, memory, and GPU activity have weights
of 0.30, 0.20, and 0.30, respectively. Cgroup CPU
and memory PSI each have a weight of 0.10, but these
measurements are unavailable in the experimental
environment. Unavailable measurements are excluded
from the weighted average.

When external CPU activity dominates and PSI is
unavailable, the combined pressure score approximates
$0.30 E_j^{\mathrm{CPU}}/0.80$. When external memory
measurements are also unavailable, the denominator
reduces to 0.60.

This explains the mean pressure scores of 0.35--0.36
in the three later studies and 0.47 in the original
Qwen2.5-7B study. Measurement availability therefore
affects the effective pressure penalty even under
comparable CPU contention.

\subsection{Routing Based on In-Flight Requests}

The router assigns a cost to each serving instance based
on the prefill computation required by an incoming request,
the current inference load, and the resource pressure.

For request $r$, instance $j$, and decision time $t$,
the routing cost is

\begin{equation}
C(r,j,t) =
C_{\mathrm{cache}}(r,j) +
C_{\mathrm{load}}(j,t) +
C_{\mathrm{pressure}}(j,t).
\end{equation}

The cache-miss cost accounts for the additional prefill
computation required when the reusable prefix is not
available at a serving instance:

\begin{equation}
C_{\mathrm{cache}}(r,j) =
\begin{cases}
0, & \text{if the prefix is local}, \\[3pt]
\lambda_C \min\left(1,\frac{T_r}{T_{\mathrm{ref}}}\right),
& \text{otherwise},
\end{cases}
\end{equation}

where $T_r$ is the reusable prefix length in tokens,
$T_{\mathrm{ref}}$ is the reference prefix length,
and $\lambda_C$ is the maximum cache-miss cost.
The cost increases with prefix length until it reaches
$\lambda_C$.

The inference load cost is based on the number of
requests assigned to each serving instance that have
not yet completed:

\begin{equation}
C_{\mathrm{load}}(j,t) =
\lambda_L \frac{N_j(t)}{N_{\mathrm{ref}}},
\end{equation}

where $N_j(t)$ is the number of in-flight requests,
$N_{\mathrm{ref}}$ is the reference load, and
$\lambda_L$ is the load weight.

The in-flight count includes requests waiting inside
vLLM and requests undergoing inference. Adding the
vLLM waiting count separately would count queued
requests twice.

The resource pressure cost accounts for resource
conditions that are not represented by cache locality
or inference load. Its computation is described in
the following subsections.

The router selects the instance with the lowest total
cost:

\begin{equation}
j^* = \arg\min_{j \in \mathcal{J}} C(r,j,t),
\end{equation}

where $\mathcal{J}$ is the set of available serving
instances. When instances have equal costs, the router
prefers the instance with fewer in-flight requests.
Remaining ties are resolved by instance identifier.

Table~\ref{tab:routing_parameters} lists the configured
routing parameters.

\begin{table}[t]
\centering
\caption{Routing parameters for in-flight request load estimation.}
\label{tab:routing_parameters}
\begin{tabular}{lcc}
\toprule
\textbf{Parameter} & \textbf{Symbol} & \textbf{Value} \\
\midrule
Cache-miss weight       & $\lambda_C$ & 0.25 \\
Load weight             & $\lambda_L$ & 0.45 \\
Pressure weight         & $\lambda_P$ & 0.80 \\
Reference prefix length & $T_{\mathrm{ref}}$ & 2048 \\
Reference load          & $N_{\mathrm{ref}}$ & 4 \\
\bottomrule
\end{tabular}
\end{table}

\subsection{Resource Pressure Penalty}

The normalized pressure score $P_j(t)$ is converted
into a routing cost using a pressure weight
$\lambda_P$:

\begin{equation}
C_{\mathrm{pressure}}^{\mathrm{raw}}(j,t) =
\lambda_P P_j(t).
\end{equation}

As resource pressure increases, the routing cost of
the affected instance increases. However, diverting
requests from that instance can increase inference
load at other instances and reduce KV-cache reuse.

To limit the influence of resource pressure,
PressureCache bounds the pressure penalty at the
load cost of one additional in-flight request:

\begin{equation}
P_{\max} = \frac{\lambda_L}{N_{\mathrm{ref}}}.
\end{equation}

The bounded pressure cost is

\begin{equation}
C_{\mathrm{pressure}}^{B}(j,t) =
\min\left(\lambda_P P_j(t), P_{\max}\right).
\end{equation}

With $\lambda_L=0.45$ and $N_{\mathrm{ref}}=4$,
the maximum pressure penalty is 0.1125.
The penalty reaches this bound when

\begin{equation}
P_j(t)\geq
\frac{\lambda_L}{N_{\mathrm{ref}}\lambda_P}
=0.140625.
\end{equation}

The mean pressure scores observed during contention
exceed this threshold. Once the bound is reached,
further increases in pressure do not affect the
routing cost. When the gate is active and the penalty reaches
its bound, the penalty is equivalent to the load
cost of one additional in-flight request.

The bound is a fixed design parameter rather than a
measured conversion between resource pressure and
serving latency.

Both bounded and unbounded pressure penalties are
supported to examine how the magnitude of the pressure
cost affects routing behavior.

\subsection{Pressure Gate}

A high pressure score does not necessarily justify
redirecting requests. If all serving instances experience
similar resource pressure, redirecting a request may not
provide a resource advantage. Responding to short-term
pressure fluctuations may also introduce unnecessary
changes in request distribution.

PressureCache uses a binary gate $G_j(t)$ to control
when the pressure penalty is applied. The gate considers
both the absolute pressure at an instance and its
pressure relative to other instances.

The pressure differential is

\begin{equation}
D_j(t) =
P_j(t) - \min_{k \ne j} P_k(t).
\end{equation}

The gate activates when both conditions hold for two
consecutive telemetry samples:

\begin{equation}
P_j(t) \geq \theta_{\mathrm{on}}
\quad \text{and} \quad
D_j(t) \geq \delta_{\mathrm{on}}.
\end{equation}

The gate deactivates when either condition holds for
two consecutive telemetry samples:

\begin{equation}
P_j(t) \leq \theta_{\mathrm{off}}
\quad \text{or} \quad
D_j(t) \leq \delta_{\mathrm{off}}.
\end{equation}

The separate activation and deactivation thresholds
provide hysteresis and reduce repeated gate transitions
caused by short-term pressure fluctuations.

The gate is evaluated during routing decisions.
Persistence counters advance only when a new telemetry
sample is observed, rather than for every incoming
request.

Telemetry samples older than ten seconds are treated
as stale. When fewer than two valid instance samples
are available, the gate is reset to its inactive state.

\begin{figure}[t]
    \centering
    \includegraphics[width=\columnwidth]
        {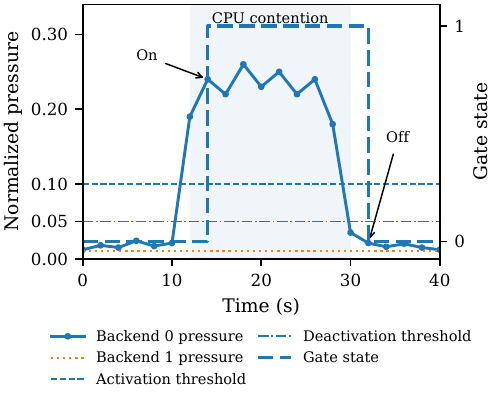}
    \caption{Synthetic pressure trace illustrating gate
activation and deactivation using hysteresis and
two-sample persistence.}
    \label{fig:pressure_gate}
\end{figure}

Figure~\ref{fig:pressure_gate} illustrates the gate
activation and deactivation mechanism.

\subsubsection{Gate Calibration}

The gate thresholds are calibrated using telemetry
collected from independent homogeneous executions of
cache-aware routing. These measurements establish the
pressure levels observed without injected resource
contention.

Let $Q_{0.99}(P)$ denote the 99th percentile of the
observed pressure scores and $Q_{0.99}(\Delta P)$
denote the 99th percentile of the absolute pressure
differences between serving instances.

The activation thresholds are

\begin{equation}
\theta_{\mathrm{on}} =
\max\left(0.10,Q_{0.99}(P)+0.05\right),
\end{equation}

\begin{equation}
\delta_{\mathrm{on}} =
\max\left(0.08,Q_{0.99}(\Delta P)+0.03\right).
\end{equation}

The homogeneous pressure P99 ranges from 0.0035 to
0.0078 across the model configurations. Both activation
thresholds remain at their predefined minimum values
after calibration.

The activation thresholds are rounded upward to the
nearest hundredth. The deactivation thresholds are

\begin{equation}
\theta_{\mathrm{off}} =
\theta_{\mathrm{on}} - 0.05,
\end{equation}

\begin{equation}
\delta_{\mathrm{off}} =
\delta_{\mathrm{on}} - 0.04.
\end{equation}

All model configurations use absolute activation and
deactivation thresholds of 0.10 and 0.05, respectively,
and differential thresholds of 0.08 and 0.04.
Activation and deactivation each require two distinct
telemetry samples.

Calibration confirms the suitability of the predefined
threshold floors for the observed homogeneous conditions.
Latency measurements are not used to select these
thresholds.

\subsubsection{Gated Routing Cost}

Combining the cache-miss cost, inference load cost,
bounded pressure penalty, and pressure gate gives

\begin{equation}
\begin{aligned}
C(r,j,t) ={}&
C_{\mathrm{cache}}(r,j)
+ \lambda_L \frac{N_j(t)}{N_{\mathrm{ref}}} \\
&+ G_j(t)
\min\left(
\lambda_P P_j(t),
\frac{\lambda_L}{N_{\mathrm{ref}}}
\right).
\end{aligned}
\label{eq:pressurecache}
\end{equation}

When $G_j(t)=0$, the pressure term is removed from
the routing cost. If the gate is inactive at all
instances, the routing function is identical to
cache-aware routing for the same router state.

\subsection{Routing Based on Outstanding Prefill Workload}

The number of in-flight requests does not account for
differences in prompt length or the amount of context
that can be reused from the KV cache. Two instances
with the same number of in-flight requests may have
different amounts of outstanding prefill computation.

PressureCache supports an alternative routing function
based on prefix affinity and outstanding uncached
prefill tokens. The reference policy is inspired by
the prefix-affinity and saturation approach described
by llm-d~\cite{llmd2026token}, but uses an independent
implementation with its own cache estimates, prefill
load accounting, and calibrated routing parameters.
The evaluation does not use the llm-d scheduler.

\subsubsection{Prefill Workload Estimation}

Let $L_r$ denote the estimated total prompt length of
request $r$. The estimated number of cached prompt
tokens at serving instance $j$ is

\begin{equation}
\widehat{K}_{r,j} =
\begin{cases}
\min(T_r,L_r), & \text{if the prefix is local}, \\
0, & \text{otherwise}.
\end{cases}
\end{equation}

The estimated number of uncached prompt tokens is

\begin{equation}
U_{r,j} = L_r - \widehat{K}_{r,j}.
\end{equation}

Prompt lengths are estimated before request dispatch
using a tokenized representative request for each
prefix group. Cached-token counts obtained after
inference are not used to make routing decisions.

The router maintains the outstanding prefill workload
for each serving instance:

\begin{equation}
I_j(t) =
\sum_{q \in \mathcal{R}_j(t)} U_{q,j},
\end{equation}

where $\mathcal{R}_j(t)$ contains requests assigned
to instance $j$ that have not yet produced their
first content token.

When a request is assigned to an instance, its estimated
uncached prompt length is added to the outstanding
prefill workload. This value is removed when the first
content-bearing response arrives or when the request
terminates.

Unlike the in-flight request count, this estimate
does not include outstanding decoding work.

\subsubsection{Prefix Affinity}

The predicted prefix affinity of request $r$ at
instance $j$ is

\begin{equation}
A_{r,j} = \frac{\widehat{K}_{r,j}}{L_r}.
\end{equation}

Serving instances are divided into warm and cold
candidate sets:

\begin{equation}
\mathcal{W}_r =
\{j \in \mathcal{J} : A_{r,j} \geq \alpha\},
\end{equation}

\begin{equation}
\mathcal{D}_r =
\mathcal{J} \setminus \mathcal{W}_r,
\end{equation}

where $\alpha=0.8$ is the prefix-affinity threshold.

The router prefers warm candidates to preserve
KV-cache reuse. However, restricting requests to
warm instances can increase queueing delay when
those instances have substantial outstanding
prefill workloads.

A saturation threshold $\tau$ determines when the
router can consider cold candidates despite the
availability of warm candidates.

\subsubsection{Resource Pressure Cost}

Resource pressure is incorporated into the outstanding
prefill workload using a token-equivalent penalty:

\begin{equation}
I_j'(t) =
I_j(t) + \beta G_j(t)P_j(t),
\end{equation}

where $\beta$ is the maximum pressure penalty in
token units.

Since $P_j(t)\in[0,1]$ and $G_j(t)\in\{0,1\}$,
the pressure penalty cannot exceed $\beta$.

If both warm and cold candidates exist, the restriction
to warm candidates is removed when

\begin{equation}
\min_{j \in \mathcal{W}_r} I_j'(t)
-
\min_{k \in \mathcal{D}_r} I_k'(t)
> \tau.
\end{equation}

The eligible candidate set is therefore

\begin{equation}
\mathcal{E}_r(t) =
\begin{cases}
\mathcal{J}, & \mathcal{W}_r=\emptyset, \\
\mathcal{J}, & \text{if saturation occurs}, \\
\mathcal{W}_r, & \text{otherwise}.
\end{cases}
\end{equation}

For each eligible instance, the router computes
the projected prefill workload after accepting the
incoming request:

\begin{equation}
C_{\mathrm{token}}(r,j,t) =
I_j'(t) + U_{r,j}.
\end{equation}

The selected serving instance is

\begin{equation}
j^* =
\arg\min_{j \in \mathcal{E}_r(t)}
C_{\mathrm{token}}(r,j,t).
\end{equation}

Ties are resolved using the instance identifier.

When the pressure penalty is disabled,
$I_j'(t)=I_j(t)$. This defines the token-aware
reference policy against which the contribution
of resource pressure is evaluated.

\subsubsection{Token Cost Calibration}

The saturation threshold and maximum pressure penalty
are expressed in token units. Both parameters are
derived using an effective prefill rate and a fixed
reference latency budget of 100~ms:

\begin{equation}
\tau = \beta =
\operatorname{round}(0.1R_{\mathrm{eff}}),
\end{equation}

where $R_{\mathrm{eff}}$ is the effective token rate
in tokens per second.

For Qwen2.5-7B, the rate is estimated from the difference
in time to first token (TTFT) between cached and uncached
requests from independent homogeneous executions.

For Mistral-7B, the rate is estimated from latency
measurements at different prompt lengths using
single-request executions with prefix caching disabled.

Table~\ref{tab:token_calibration} lists the resulting
token rates and routing parameters.

\begin{table}[t]
\centering
\caption{Token cost calibration parameters.}
\label{tab:token_calibration}
\begin{tabular}{lrr}
\toprule
\textbf{Model} &
\textbf{$R_{\mathrm{eff}}$ (tokens/s)} &
\textbf{$\tau=\beta$} \\
\midrule
Qwen2.5-7B & 14,856 & 1486 \\
Mistral-7B  & 14,389 & 1439 \\
\bottomrule
\end{tabular}
\end{table}

These rates are derived from latency measurements
rather than peak GPU prefill throughput. The 100~ms
budget is a fixed design parameter. Neither the
budget nor the resulting token costs are selected
using the contention experiment outcomes.

\subsection{Influence of Resource Pressure on Prefix Affinity}

The relationship between the maximum pressure penalty
$\beta$ and the saturation threshold $\tau$ determines
when resource pressure can remove the restriction to
warm candidates.

Consider two serving instances, a warm instance $w$
and a cold instance $c$. Their pressure-adjusted
prefill workload difference is

\begin{equation}
\begin{aligned}
I_w'(t)-I_c'(t) ={}&
I_w(t)-I_c(t) \\
&+\beta\left(
G_w(t)P_w(t)-G_c(t)P_c(t)
\right).
\end{aligned}
\end{equation}

Since the gated pressure scores are bounded between
zero and one,

\begin{equation}
I_w'(t)-I_c'(t)
\leq I_w(t)-I_c(t)+\beta.
\end{equation}

When $I_w(t)\leq I_c(t)$ and $\beta=\tau$,

\begin{equation}
I_w'(t)-I_c'(t)\leq\tau.
\end{equation}

The saturation condition requires the pressure-adjusted
workload difference to exceed $\tau$. Resource pressure
alone cannot therefore remove the warm candidate
restriction when the warm instance has an outstanding
prefill workload no greater than that of the cold
instance.

When the warm instance has an active pressure gate
and the cold instance has no pressure penalty, the
saturation condition becomes

\begin{equation}
I_w(t)-I_c(t)>(1-P_w(t))\tau.
\end{equation}

At the observed mean pressure of approximately 0.35,
the effective penalty is approximately 521 tokens for
Qwen2.5-7B and 506 tokens for Mistral-7B. Under these
conditions, the outstanding prefill workload at the
warm instance must exceed that of the cold instance
by approximately $0.65\tau$ before pressure can remove
the warm restriction.

Resource pressure can also influence selection among
multiple eligible candidates.

\subsection{Routing Policy Configurations}

The routing functions support different combinations
of cache locality, inference load, resource pressure,
penalty bounding, and pressure gating.

For routing based on in-flight requests, the cache-aware
policy excludes the resource pressure term. The
remaining policies incorporate bounded or unbounded
pressure penalties, with or without the pressure gate.

\begin{table}[t]
\centering
\caption{Pressure configurations for routing based on
in-flight requests.}
\label{tab:request_routing_policies}
\begin{tabular}{lc}
\toprule
\textbf{Policy} & \textbf{Pressure Cost} \\
\midrule
Cache-aware & $0$ \\
Unbounded & $\lambda_P P_j$ \\
Bounded & $\min(\lambda_P P_j,P_{\max})$ \\
Gated unbounded & $G_j\lambda_P P_j$ \\
Gated bounded & $G_j\min(\lambda_P P_j,P_{\max})$ \\
\bottomrule
\end{tabular}
\end{table}

Table~\ref{tab:request_routing_policies} lists these
configurations. All configurations use the same
cache-miss and inference load costs.

For routing based on outstanding prefill workload,
three configurations are used. The token-aware reference
excludes resource pressure. The CPU-pressure configuration
uses the measured pressure scores and corresponding
gate states. The swapped-pressure configuration exchanges
these measurements between serving instances.

Let $\pi(j)$ denote the other serving instance in
the two-instance deployment. The pressure-adjusted
prefill workload for the swapped-pressure configuration
is

\begin{equation}
I_j^{\mathrm{swap}}(t) =
I_j(t) +
\beta G_{\pi(j)}(t)P_{\pi(j)}(t).
\end{equation}

This configuration preserves the magnitude and
activation of the pressure penalty but assigns it
to the opposite serving instance. It allows the
evaluation to examine whether associating resource
pressure with the correct instance affects serving
performance.

\begin{table}[t]
\centering
\caption{Pressure configurations for routing based on
outstanding prefill workload.}
\label{tab:token_routing_policies}
\begin{tabular}{lc}
\toprule
\textbf{Policy} & \textbf{Pressure Cost (tokens)} \\
\midrule
Token-aware reference & $0$ \\
Token-aware CPU pressure & $\beta G_jP_j$ \\
Swapped pressure & $\beta G_{\pi(j)}P_{\pi(j)}$ \\
\bottomrule
\end{tabular}
\end{table}

When the pressure gates are inactive at all serving
instances, the three token-aware configurations use
identical routing functions. Similarly, the gated
request-load configurations reduce to cache-aware
routing.

This allows independent executions of these configurations
under homogeneous resource conditions to be compared
without differences in the active routing function.

\section{Experimental Design}

\subsection{Experimental Environment}

The experiments run on a single Slurm compute node with
two NVIDIA A100 GPUs, each with 80~GB of GPU memory.
Each serving instance uses one GPU and ten assigned
CPU cores. Both instances run vLLM 0.11.2 within
Apptainer containers.

We evaluate Qwen2.5-7B-Instruct, Qwen2.5-32B-Instruct,
and Mistral-7B-Instruct-v0.3 using bfloat16 precision.
Table~\ref{tab:experiment_config} lists the serving
and workload configurations.

\begin{table}[t]
\centering
\caption{Experimental configurations.}
\label{tab:experiment_config}
\small
\begin{tabular}{lccc}
\toprule
\textbf{Parameter} & \textbf{Qwen} & \textbf{Qwen}
& \textbf{Mistral} \\
& \textbf{7B} & \textbf{32B} & \textbf{7B} \\
\midrule
CPU cores per instance & 10 & 10 & 10 \\
KV-cache blocks        & 2048 & 1024 & 2048 \\
Tokens per block       & 16 & 16 & 16 \\
Max. sequence length   & 4096 & 4096 & 4096 \\
Max. active sequences  & 4 & 4 & 4 \\
Client concurrency     & 96 & 32 & 96 \\
Prefix groups          & 32 & 32 & 32 \\
Arrival rate (req/s)   & 8 & 0.7 & 8 \\
Output token limit     & 48 & 48 & 48 \\
Duration (s)           & 75 & 320 & 75 \\
Contention start (s)   & 20 & 100 & 20 \\
Contention duration (s)& 40 & 160 & 40 \\
\bottomrule
\end{tabular}
\end{table}

The Qwen2.5-32B configuration uses a smaller KV-cache
allocation and a lower request arrival rate to accommodate
its computational and memory requirements. Comparisons
across these configurations therefore examine routing
performance under different serving conditions.

\subsection{Workload Design}

The workload consists of requests containing reusable
prompt prefixes and request-specific suffixes.
Request arrival schedules follow a Poisson process
and are generated before execution. Prefix selection
follows a Zipf distribution with exponent 1.0.
The client concurrency limit constrains request dispatch
without modifying the scheduled arrivals.

The workload contains 32 prefix groups, each constructed
using 56 repetitions of a context-specific sentence.
Prefix lengths range from 2409 to 2577 tokens for the
Qwen models and from 2578 to 2914 tokens for Mistral-7B.
Their combined token length exceeds the total KV-cache
capacity of the two serving instances.

Each run begins with a cache reset followed by sequential
warm-up requests for all prefix groups in a seed-dependent
random order. Warm-up requests use round-robin routing
and a four-token generation limit. The router then resets
its policy state without clearing the warmed cache and
allows a three-second settling period.

Routing policies within each study receive the same
request sequences and arrival schedules for a given seed.

The original Qwen2.5-7B study permits generation to
terminate before the 48-token output limit. The remaining
three studies require exactly 48 generated tokens per
request. Fixing the output length removes differences
in generation length between policy executions but does
not remove differences in batching, queueing, or cache
state.

\subsection{Resource Contention}

Each routing policy is evaluated under two resource
conditions.

\begin{itemize}
    \item \textbf{Homogeneous:} Both serving instances
    operate without injected resource contention.

    \item \textbf{Contended:} Ten external CPU workers
    execute on the CPU cores assigned to one serving
    instance. The second instance receives no injected
    contention.
\end{itemize}

CPU contention is generated using ten compute-intensive
Python worker processes pinned to the assigned CPU
cores of the first serving instance. The backend
supervisor launches these workers within the same
Slurm execution context but outside the serving
process tree.

The workers compete with the serving processes without
changing the request workload, GPU allocation, or
KV-cache capacity. The first instance receives the
injected contention in all studies.

Each contended run contains a measurement interval
before, during, and after CPU contention. Requests are
assigned to these intervals according to their arrival
times and the recorded start and end times of contention.

For homogeneous runs, we use the corresponding
measurement interval to compare performance in the
absence of injected contention. The interval preceding
contention in the contended runs provides an additional
control.

The homogeneous and pre-contention intervals allow us
to examine routing behavior and latency differences when
the resource pressure penalty is inactive.

\subsection{Calibration}

Pressure gate calibration uses four independent
homogeneous workload seeds for each model:
101--104 for Qwen2.5-7B, 511--514 for Qwen2.5-32B,
and 711--714 for Mistral-7B.

Token cost calibration for Qwen2.5-7B uses differences
in TTFT and uncached prompt tokens between requests
sharing the same prefix within each calibration seed.
The effective token rate is derived from the median
latency difference per uncached token across seeds.

For Mistral-7B, the same calibration procedure does
not satisfy the predefined stability requirements.
We therefore estimate the token rate using independent
single-GPU measurements with prefix caching disabled.
The calibration uses prompt lengths of 512, 1024, 2048,
and 3072 tokens with one generated token across twelve
randomized measurement blocks.

The resulting parameters are fixed before the main
experiments. Calibration and evaluation use disjoint
workload seeds. The two token calibration procedures
estimate different quantities and are not directly
equivalent.

\subsection{Routing Policy Evaluation}

We conduct four studies to evaluate resource-aware
routing across model configurations and inference
load estimation methods. Each study uses ten workload
seeds under homogeneous and contended resource
conditions.

The in-flight request studies compare three policies:

\begin{itemize}
    \item Cache-aware routing without resource pressure.
    \item Routing with a bounded resource pressure penalty.
    \item Routing with a bounded and gated resource
    pressure penalty.
\end{itemize}

These comparisons examine the effect of incorporating
resource pressure into cache-aware routing and the
additional effect of restricting the penalty through
gating.

The outstanding prefill workload studies compare five
policies:

\begin{itemize}
    \item Cache-aware routing.
    \item Routing with a bounded and gated pressure
    penalty based on in-flight requests.
    \item Token-aware routing without resource pressure.
    \item Token-aware routing with measured resource
    pressure.
    \item Token-aware routing with swapped pressure
    measurements.
\end{itemize}

The comparison between token-aware routing with and
without resource pressure examines the effect of
adding the pressure term while retaining the same
cache affinity and prefill workload estimation.
The swapped-pressure policy examines whether routing
performance depends on associating the pressure
measurements with the correct serving instance.

\begin{table*}[t]
\centering
\caption{Configuration of the four confirmation studies.}
\label{tab:confirmation_studies}
\begin{tabular}{llrrrr}
\toprule
\textbf{Model} &
\textbf{Load Estimation Under Study} &
\textbf{Workload Seeds} &
\textbf{Policies} &
\textbf{Runs} &
\textbf{Requests} \\
\midrule
Qwen2.5-7B  & In-flight requests
& 201--210 & 3 & 60 & 35,814 \\
Qwen2.5-32B & In-flight requests
& 521--530 & 3 & 60 & 13,314 \\
Qwen2.5-7B  & Outstanding prefill workload
& 601--610 & 5 & 100 & 60,460 \\
Mistral-7B  & Outstanding prefill workload
& 731--740 & 5 & 100 & 60,320 \\
\midrule
\textbf{Total} & & & & \textbf{320} & \textbf{169,908} \\
\bottomrule
\end{tabular}
\end{table*}

The execution order of routing policies and resource
conditions is randomized within each study.
Table~\ref{tab:confirmation_studies} lists the completed
runs and request counts.

Each study defines its workload, routing parameters,
primary comparison, and statistical confirmation
criteria before execution. The studies are analyzed
separately because their workload settings and routing
functions differ.

\subsection{Statistical Evaluation}

The primary metric is P95 end-to-end service latency,
measured from request dispatch to completion.
The primary comparisons evaluate gated routing against
cache-aware routing and token-aware routing with pressure
against its pressure-free reference.

We calculate P95 latency separately for each workload
seed and estimate the mean paired difference using
10,000-resample bootstrap 95\% confidence intervals.
Confirmation requires an upper interval bound below
zero and a two-sided exact sign-test $p$-value of at
most 0.05. Secondary comparisons use Holm-adjusted
$p$-values within each study.

Unless otherwise specified, reported metrics are averaged
across seeds with equal weight. Under homogeneous
conditions, a 5\% increase in mean P95 latency serves
as a descriptive performance threshold rather than
an equivalence test.

\section{Results and Analysis}

\subsection{Contention Detection and Routing Response}

During CPU contention, the mean external CPU activity
at the contended instance reaches 92.22\% for
Qwen2.5-7B and 92.45\% for Mistral-7B. At the
uncontended instance, the corresponding values are
0.20\% and 0.23\%. The estimator distinguishes the
contended instance from the uncontended instance
in both configurations.

Table~\ref{tab:routing_response} shows the pressure
gate activation rate and the percentage of routing
decisions affected by resource pressure. The gate
activation rate measures the fraction of requests
for which at least one pressure gate is active.
Routing changes are measured by comparing instance
selection with and without the pressure penalty
using the same router state.

\begin{table}[t]
\centering
\caption{Routing response during CPU contention.}
\label{tab:routing_response}
\small
\begin{tabular}{lrr}
\toprule
\textbf{Configuration} &
\textbf{Gate (\%)} &
\textbf{Changed (\%)} \\
\midrule
Qwen 7B (in-flight)  & 91.5 & 16.7 \\
Qwen 32B (in-flight) & 97.9 & 22.3 \\
Qwen 7B (token)      & 91.6 & 30.0 \\
Mistral 7B (token)   & 92.1 & 18.8 \\
\bottomrule
\end{tabular}
\end{table}

Resource pressure changes between 16.7\% and 30.0\%
of routing decisions across the four primary comparisons.
The gated pressure-aware policies produce no
pressure-induced routing changes under homogeneous
conditions or before contention begins.

Without gating, the bounded penalty changes 6.9\%
and 5.7\% of decisions during homogeneous and
pre-contention conditions, respectively, for
Qwen2.5-7B. The corresponding values for Qwen2.5-32B
are 10.4\% and 9.1\%, calculated across pooled requests.

In the evaluated configurations, gating eliminates
pressure-induced routing changes during homogeneous
and pre-contention conditions. However, detecting contention and changing instance
selection do not necessarily reduce serving latency.

\subsection{Impact on Serving Performance}

Table~\ref{tab:primary_results} presents the primary
latency comparisons across the four studies.
The reported differences are calculated from
per-seed P95 service latency during CPU contention.
Negative values indicate lower latency with
resource-aware routing.

\begin{table*}[t]
\centering
\caption{Primary P95 service latency comparisons during
CPU contention. All latency values are in milliseconds.}
\label{tab:primary_results}
\small
\begin{tabular}{lrrrrrr}
\toprule
\textbf{Configuration} &
\textbf{Reference} &
\textbf{CPU-aware} &
\textbf{Difference} &
\textbf{95\% CI} &
\textbf{Improved} &
\textbf{$p$} \\
\midrule
Qwen 7B (in-flight)
& 1028.4 & 960.5 & $-67.9$
& $[-106.9,-19.9]$ & 9/10 & 0.0215 \\

Qwen 32B (in-flight)
& 3953.4 & 3907.1 & $-46.4$
& $[-152.8,52.6]$ & 6/10 & 0.7539 \\

Qwen 7B (token)
& 2494.5 & 2104.9 & $-389.6$
& $[-618.0,-157.0]$ & 7/10 & 0.3438 \\

Mistral 7B (token)
& 3589.5 & 3576.2 & $-13.4$
& $[-886.1,805.1]$ & 6/10 & 0.7539 \\
\bottomrule
\end{tabular}
\end{table*}

The Qwen2.5-7B in-flight request configuration
reduces mean P95 latency by 6.61\%, with improvements
in nine of ten workload seeds. This is the only
primary comparison that satisfies both confirmation
criteria.

The Qwen2.5-32B configuration reduces mean P95
latency by 1.17\%. The improvement occurs in six
of ten seeds, and the confidence interval includes
both latency improvements and regressions.

For token-aware routing with Qwen2.5-7B, adding
resource pressure reduces mean P95 latency by
15.62\%. Although the confidence interval excludes
zero, only seven of ten seeds show improvements.
The result does not satisfy the sign-test criterion.

Retrospective analysis of homogeneous and pre-contention
intervals shows that 9 of 20 comparisons between
equivalent routing policies also produce bootstrap
intervals excluding zero. Two interval bounds lie
within approximately 0.3~ms of zero. These comparisons
share executions and do not constitute independent
estimates of the false-positive rate.

For Qwen2.5-32B, the pre-contention comparison between
gated and cache-aware routing produces a mean P95
difference of $-10.8$~ms, with a 95\% confidence interval
of $[-18.9,-4.1]$~ms and improvements in nine of ten
seeds. Both numerical confirmation conditions are
satisfied despite the inactive pressure gate.

For Mistral-7B, the mean difference of $-13.4$~ms
is small relative to the paired standard deviation
of 1437~ms. The confidence interval includes substantial
latency improvements and regressions.

\begin{figure*}[t]
    \centering
    \includegraphics[width=\textwidth]
        {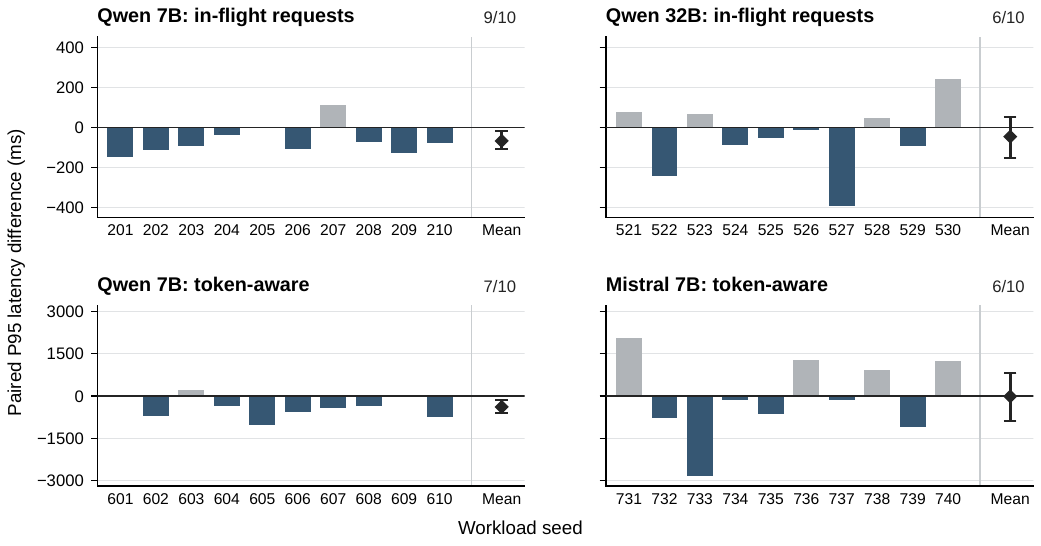}
    \caption{Paired P95 service latency differences across
    workload seeds during CPU contention. Negative bars
    indicate latency improvements. Diamonds and error bars
    represent mean differences and paired bootstrap 95\%
    confidence intervals.}
    \label{fig:primary_comparisons}
\end{figure*}

Figure~\ref{fig:primary_comparisons} shows the variation
in latency differences across workload seeds.
The four comparisons differ substantially in effect
magnitude, uncertainty, and consistency across seeds.
Only the original Qwen2.5-7B comparison satisfies
the predefined confirmation criteria.

To examine the influence of latency differences
observed before contention, we calculate an adjusted
difference for each workload seed:

\begin{equation}
D_s^{\mathrm{adj}} =
D_s^{\mathrm{during}}-D_s^{\mathrm{pre}},
\end{equation}

where each term denotes the paired P95 latency
difference within the corresponding interval.

The adjusted mean differences are $-71.8$, $-35.6$,
$-380.6$, and $+14.2$~ms for the four studies in
Table~\ref{tab:primary_results}, with favorable
differences in eight, six, eight, and six seeds,
respectively.

The adjustment preserves the magnitude of the mean
latency reductions in both Qwen2.5-7B studies, but
neither comparison reaches nine favorable seeds.
This retrospective comparison does not replace the
predefined primary analysis.

\subsection{Influence of Routing Policy, Cache Reuse,
and Inference Load}

Table~\ref{tab:policy_performance} compares all five
routing policies evaluated with Qwen2.5-7B and Mistral-7B.

\begin{table}[t]
\centering
\caption{Mean per-seed P95 service latency during CPU
contention across routing policies, in milliseconds.}
\label{tab:policy_performance}
\small
\begin{tabular}{lrr}
\toprule
\textbf{Routing Policy} &
\textbf{Qwen 7B} &
\textbf{Mistral 7B} \\
\midrule
Cache-aware        & \textbf{1853.3} & 3313.0 \\
Gated (in-flight)  & 2063.9 & \textbf{2917.2} \\
Token-aware        & 2494.5 & 3589.5 \\
Token-aware + CPU  & 2104.9 & 3576.2 \\
Swapped pressure   & 2808.1 & 4370.7 \\
\bottomrule
\end{tabular}
\end{table}

Cache-aware routing produces the lowest mean P95
latency for Qwen2.5-7B, while gated routing based on
in-flight requests produces the lowest value for
Mistral-7B.

The original Qwen2.5-7B comparison between gated and
cache-aware routing shows a reduction of 67.9~ms.
In the subsequent fixed-output study, the same policy
comparison produces a regression of 210.6~ms, with
higher latency in eight of ten seeds. The earlier
improvement is therefore not reproduced under the
later experimental configuration.

The implemented token-aware reference produces
higher mean P95 latency than cache-aware routing in
both 7B configurations. For Qwen2.5-7B, the increase
is 34.60\%, with regressions in nine of ten seeds.
This comparison concerns our implementation and
does not evaluate the performance of llm-d.

Table~\ref{tab:secondary_results} presents the predefined
secondary comparisons across the four studies.

\begin{table}[t]
\centering
\caption{Secondary comparisons during CPU contention.
Differences are in P95 service E2E latency, except
where TTFT is specified. G, C, B, T, P, and S denote
gated, cache-aware, bounded, token-aware, token-aware
with pressure, and swapped-pressure routing,
respectively.}
\label{tab:secondary_results}
\small
\setlength{\tabcolsep}{3pt}
\begin{tabular}{llrrr}
\toprule
\textbf{Study} &
\textbf{Contrast} &
\textbf{$\Delta$ (ms)} &
\textbf{Wins} &
\textbf{$p_{\mathrm{adj}}$} \\
\midrule
Qwen 7B & G--C (TTFT) & $+0.5$ & 5/10 & 1.000 \\
         & G--B & $-16.8$ & 6/10 & 1.000 \\
\midrule
Qwen 32B & G--C (TTFT) & $-18.7$ & 6/10 & 0.754 \\
          & G--B & $-12.3$ & 3/10 & 0.688 \\
\midrule
Qwen 7B & P--S & $-703.2$ & 8/10 & 0.109 \\
(token) & G--T & $-430.6$ & 9/10 & 0.043 \\
\midrule
Mistral 7B & P--S & $-794.6$ & 7/10 & 0.688 \\
           & G--T & $-672.3$ & 7/10 & 0.688 \\
\bottomrule
\end{tabular}
\end{table}

Neither in-flight request study establishes an
improvement in P95 TTFT or an additional latency
benefit from gating over bounding. In exploratory
comparisons, bounded routing reduces mean P95 latency
relative to cache-aware routing by 51.1~ms for
Qwen2.5-7B and 34.1~ms for Qwen2.5-32B, with
improvements in seven of ten seeds for both.

The only secondary comparison satisfying the adjusted
sign-test criterion is gated routing against the
Qwen2.5-7B token-aware reference. However, gated
routing also reduces P95 latency by 107.6~ms under
homogeneous conditions (9/10 seeds) and 142.4~ms
before contention (10/10 seeds). The advantage
therefore exists without an active pressure penalty
and does not establish a benefit from resource pressure.

Correctly assigned pressure produces lower mean P95
latency than swapped pressure in both token-aware
studies. However, swapped pressure also increases
latency relative to the pressure-free token reference
by 313.6~ms for Qwen2.5-7B and 781.2~ms for
Mistral-7B. The comparison includes the adverse
effect of assigning pressure to the wrong instance
and does not independently establish the benefit
of correctly assigned pressure.

We evaluate ledger prediction accuracy by comparing
predicted cache locality at the selected instance
against the cached-token counts reported by vLLM.
A request is classified as a cache hit when at least
50\% of its reusable prefix tokens are cached.

Across the primary policy pairs, mean prediction
accuracy ranges from 93.1\% to 97.4\% over the
complete contended runs.

Among the 949 routing decisions changed by resource
pressure in Qwen2.5-7B, only 12 reduce predicted
cache affinity. For Mistral-7B, the corresponding
count is 22 out of 599.

Predicted affinity increases in 132 and 121 decisions
and remains unchanged in 805 and 456 decisions for
Qwen2.5-7B and Mistral-7B, respectively.

Adding resource pressure increases the actual cached
prompt fraction by 3.57 percentage points for
Qwen2.5-7B (9/10 seeds) and 2.89 percentage points
for Mistral-7B (7/10 seeds).

Under homogeneous conditions, the within-seed standard
deviation of the cached prompt fraction across equivalent
token-aware policies is 1.18 and 2.04 percentage points,
respectively. For Mistral-7B, one seed shows a range of
9.59 percentage points across equivalent executions.
These measurements provide context for the observed
cache-reuse gains but do not estimate treatment-effect
uncertainty under contention.

For Qwen2.5-7B, adding resource pressure reduces mean
active sequence occupancy at the contended instance
from 90.8\% to 71.8\%, while occupancy at the
uncontended instance increases from 72.0\% to 79.0\%.
For Mistral-7B, the corresponding changes are from
89.5\% to 85.8\% and from 76.5\% to 83.4\%.

Occupancy is measured as the number of running
sequences reported by vLLM relative to the configured
limit of four active sequences per instance.

The mean number of waiting requests at the
uncontended instance decreases from 1.240 to 1.095
for Qwen2.5-7B but increases from 2.840 to 3.465
for Mistral-7B.

These observations do not support a common explanation
for the latency results based solely on cache loss
or increased queueing at the uncontended instance.
Cache residency and inference load change throughout
each execution and depend on the preceding routing
decisions and request completions.

\subsection{Execution Variability}

We examine execution variability retrospectively using
the homogeneous runs from the four confirmation studies.
With the pressure gates inactive, gated routing reduces
to cache-aware routing, and the three token-aware
policies execute the same routing function.

Despite using identical workload seeds and routing
functions, these separate executions produce different
request distributions and latency measurements.

Table~\ref{tab:execution_variability} summarizes
these differences. Routing disagreement is the
percentage of matched requests assigned to different
instances across two executions. Tail request overlap
measures the percentage of requests among the slowest
5\% that are common to both executions.

Both metrics use the complete homogeneous runs.
P95 latency variability is calculated using the
measurement windows corresponding to the contention
intervals.

\begin{table}[t]
\centering
\caption{Execution variability among equivalent routing
policies under homogeneous resource conditions.}
\label{tab:execution_variability}
\small
\setlength{\tabcolsep}{3pt}
\begin{tabular}{lrrr}
\toprule
\textbf{Configuration} &
\textbf{Disagree} &
\textbf{Overlap} &
\textbf{Rel. SD} \\
\midrule
Qwen 7B (in-flight)  & 15\% & 71\% & -- \\
Qwen 32B (in-flight) & 2\%  & 93\% & -- \\
Qwen 7B (token)      & 18--20\% & 62--66\% & 3.6\% \\
Mistral 7B (token)   & 26--28\% & 42--54\% & 12.5\% \\
\bottomrule
\end{tabular}
\end{table}

Routing disagreement varies substantially across the
four studies. For Qwen2.5-32B, nine of ten seeds
produce identical routing decisions, and the mean
tail request overlap reaches 93\%. However, this
configuration also differs in model size, request
arrival rate, and KV-cache capacity.

The relative standard deviation of P95 latency is
reported for the token-aware studies, which provide
three equivalent policy executions per seed.

To measure latency variability independently of
differences between workload seeds, we calculate
the sample variance of P95 latency across the three
equivalent policy executions for each seed.

The within-seed standard deviation is calculated as

\begin{equation}
\sigma_{\mathrm{exec}} =
\sqrt{
\frac{1}{n}\sum_{s=1}^{n}
\frac{\sum_{k=1}^{3}(Y_{s,k}-\bar{Y}_s)^2}{2}
},
\end{equation}

where $Y_{s,k}$ is the P95 latency of execution $k$
for seed $s$, and $\bar{Y}_s$ is the mean across
the three executions.

\begin{figure}[t]
    \centering
    \includegraphics[width=\columnwidth]
        {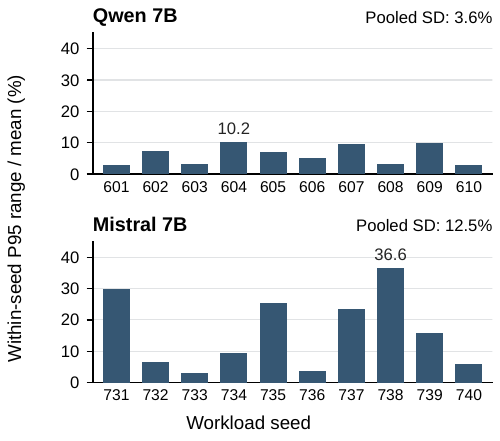}
    \caption{Within-seed P95 latency variation across three
    equivalent routing policies under homogeneous conditions.
    Each bar represents the difference between the maximum
    and minimum P95 latency, normalized by their mean.}
    \label{fig:execution_variability}
\end{figure}

Figure~\ref{fig:execution_variability} shows the relative
variation in P95 latency across the three executions
for each workload seed. Mistral-7B exhibits greater
variation across most seeds. The pooled within-seed
standard deviation is 42~ms for Qwen2.5-7B and 212~ms
for Mistral-7B, corresponding to 3.6\% and 12.5\% of
their respective mean P95 latencies.

For Mistral-7B, seed 738 produces a P95 latency
of 1885~ms under the token-aware reference and
2794~ms under the CPU-aware configuration.
The swapped-pressure configuration produces a
similar value of 2774~ms.

Since the pressure gates remain inactive, these
differences cannot be attributed to the application
of the pressure penalty.

Across all ten seeds, the Mistral-7B CPU-aware
configuration increases mean P95 latency by 7.24\%
under homogeneous conditions, exceeding the predefined
5\% descriptive threshold. The mean difference is
119.7~ms, with a 95\% confidence interval of
$[-13.8,312.3]$~ms and improvements in three of ten
seeds.

Seed 738 accounts for approximately 76\% of the
summed paired latency differences and 60.1\% of
the total within-seed variance across the three
equivalent token-aware policies.

The corresponding Qwen2.5-7B configuration reduces
mean P95 latency by 3.29\%.

We also examine whether paired latency differences
are associated with execution order. For each seed,
we subtract the reference policy's execution position
from that of the pressure-aware policy and calculate
its Pearson correlation with the paired P95 latency
difference.

For Qwen2.5-7B and Qwen2.5-32B in-flight routing,
the Pearson correlations between execution-position
differences and pre-contention latency differences
are $-0.85$ and $0.15$, respectively. During contention,
the corresponding correlations are $0.03$ and $-0.74$.

For the Qwen2.5-7B and Mistral-7B token-aware
comparisons, the correlations during contention
are $0.02$ and $0.12$, respectively.

Execution order is associated with latency differences
in some configurations, but does not provide a common
explanation across the four studies.

\subsection{Consistency of Measured Latency Improvements}

The primary comparisons show that a reduction in
mean P95 latency does not necessarily establish
a consistent improvement across workload seeds.
With ten nonzero paired differences, confirming a
latency reduction at the 0.05 significance level
requires at least nine favorable seeds.

Let $W$ denote the number of favorable seed pairs.
Assuming independent pairs with a common probability
$q$ of latency improvement, the probability of
observing at least nine favorable pairs is

\begin{equation}
\Pr(W\geq9)=10q^9(1-q)+q^{10}.
\end{equation}

Even when the probability of improvement is 0.8,
the probability of observing improvements in at least
nine of ten pairs is only 37.6\%.

To examine the sensitivity of the sign test retrospectively,
we assume normally distributed paired latency differences
with expected reduction $\mu$ and standard deviation
$\sigma_d$.

\begin{equation}
q=\Phi\left(\frac{\mu}{\sigma_d}\right),
\end{equation}

where $\Phi$ is the standard normal cumulative
distribution function.

The paired latency standard deviations during
contention are 397~ms for Qwen2.5-7B token-aware
routing and 1437~ms for Mistral-7B.

If homogeneous executions are independent with equal
variance, their expected paired standard deviations
are $\sqrt{2}\sigma_{\mathrm{exec}}$, corresponding
to approximately 59~ms and 300~ms, respectively.

The larger paired variability under contention may
reflect differences in treatment effects across
workload seeds, increased execution variability,
or both.

Table~\ref{tab:confirmation_sensitivity} examines
sign-test sensitivity using the observed paired
standard deviations during contention.

\begin{table}[t]
\centering
\caption{Retrospective sign-test sensitivity.
The expected latency reduction $\mu=1.6\sigma_d$
corresponds to approximately 90\% probability of
obtaining at least nine favorable seed pairs under
the assumed normal distribution. Values are in
milliseconds.}
\label{tab:confirmation_sensitivity}
\small
\begin{tabular}{lrr}
\toprule
\textbf{Configuration} &
$\boldsymbol{\sigma_d}$ &
$\boldsymbol{1.6\sigma_d}$ \\
\midrule
Qwen 7B (in-flight)  & 76   & 121 \\
Qwen 32B (in-flight) & 177  & 284 \\
Qwen 7B (token)      & 397  & 635 \\
Mistral 7B (token)   & 1437 & 2299 \\
\bottomrule
\end{tabular}
\end{table}

Under the assumed distribution, an expected latency
reduction of one paired standard deviation gives
approximately a 51\% probability of obtaining at
least nine favorable seed pairs. Increasing the
expected reduction to 1.6 standard deviations raises
this probability to approximately 90\%.

These estimates use variability measured from the same
ten confirmation seeds and are not prospective power
calculations. The additional bootstrap confidence
interval requirement can further reduce the probability
of confirmation.

Retrospective comparisons show that resource-aware
token routing improves mean, median, and P75 service
latency in nine of ten Qwen2.5-7B seeds, and P90
and P99 latency in eight seeds. For Mistral-7B,
the number of favorable seeds ranges from five to
six across the same metrics.

These comparisons show that the measured consistency
also depends on the latency metric. They do not
replace the predefined P95 comparison.

The observed latency differences must therefore be
interpreted alongside their variation across executions
and the number of independent workload seeds.

\subsection{Ablation and Workload Sensitivity}

Following the original ten-seed Qwen2.5-7B
confirmation study, additional four-seed experiments
examine the influence of contention intensity,
request arrival rate, prefix working set size,
KV-cache capacity, and pressure penalty configuration
on routing based on in-flight requests.

\begin{table}[t]
\centering
\caption{Exploratory workload sensitivity results for
Qwen2.5-7B. Differences represent gated minus cache-aware
P95 service latency during CPU contention.}
\label{tab:workload_sensitivity}
\small
\begin{tabular}{lr}
\toprule
\textbf{Configuration} & \textbf{Difference (ms)} \\
\midrule
2 CPU workers, 8 req/s   & $-0.8$ \\
5 CPU workers, 8 req/s   & $-16.4$ \\
10 CPU workers, 8 req/s  & $+21.5$ \\
10 CPU workers, 6 req/s  & $-34.3$ \\
10 CPU workers, 10 req/s & $-129.7$ \\
48 prefix groups        & $+33.2$ \\
2048 KV blocks, fixed output & $+391.4$ \\
1536 KV blocks, fixed output & $+112.8$ \\
\bottomrule
\end{tabular}
\end{table}

Table~\ref{tab:workload_sensitivity} shows that latency
differences vary across workload configurations.
Both fixed-output cache capacity experiments produce
latency regressions with gated routing, consistent
with the regression observed in the subsequent
Qwen2.5-7B confirmation study.

In the four-seed pressure penalty ablation, bounded
routing reduces mean P95 latency by 135.7~ms relative
to cache-aware routing, compared with 69.6~ms for
gated routing.

The original ten-seed confirmation produces the
opposite ordering, with reductions of 51.1~ms
and 67.9~ms for bounded and gated routing,
respectively. Neither configuration establishes
a consistent advantage over the other.

These comparisons indicate that routing performance
depends on the workload and serving configuration.
Given the limited number of seeds, they are treated
as exploratory results rather than independent
confirmation of these relationships.

\section{Discussion and Limitations}

The effectiveness of resource-aware routing depends
on more than the accuracy of resource measurements.
Although the pressure estimator detects external CPU
contention and influences routing decisions, the
resulting latency improvements vary across serving
configurations. Resource pressure identifies an
unfavorable resource condition but does not directly
estimate the cost of executing a request under that
condition.

The observed differences in cache reuse, inference load,
and latency are consistent with the dependence of
serving state on preceding routing decisions and
request completions. However, the experiments do not
isolate the individual contributions of these factors
to the measured latency differences.

Independent executions of equivalent routing policies
produce different request distributions and latency
measurements under homogeneous resource conditions.
Workload pairing controls the offered workload but
does not eliminate execution variability.

Since executions occur at different positions within
the randomized run order, the measured variability
may include both differences in serving state evolution
and temporal changes in resource conditions. The
experiments do not separate these sources of variability.
Each confirmation study uses a single compute allocation
without replication across machines or execution days.

Our evaluation is limited to two serving instances
on a single physical node, synthetic repeated-prefix
workloads, and injected CPU contention. The experiments
establish detection of the injected contention but
do not determine whether the pressure signal provides
additional predictive information beyond cache locality
and inference load.

Generalization to GPU contention, memory contention,
multi-node deployments, and production workloads
remains untested.

Execution variability is measured under homogeneous
resource conditions. Equivalent routing policies are
not independently repeated under CPU contention.
The extent to which contention influences execution
variability remains an open question.

The archived request traces reproduce the reported
results across all four studies. However, uncommitted
source changes in the original Qwen2.5-7B and
Qwen2.5-32B studies prevent reconstruction of their
exact source states. The two token-aware studies
retain clean source revisions.

\section{Conclusion}

We investigated the effectiveness of resource-aware
routing in distributed LLM serving using PressureCache,
which combines resource measurements with KV-cache
locality and inference load.

Across four controlled studies, external CPU pressure
influenced between 16.7\% and 30.0\% of routing
decisions during contention. However, only one of the four primary comparisons
satisfied the predefined criteria for a reduction
in P95 service latency.

Routing effectiveness varied across inference load
estimation methods and workload configurations.
Resource-aware routing altered cache reuse and
inference load distribution, but these changes did
not consistently reduce tail latency.

Independent executions of equivalent routing policies
also produced differences in request distribution,
cache reuse, and tail latency.

Our findings establish that detecting resource
contention and responding to it through routing
are not sufficient to establish a consistent
performance benefit. Evaluating resource-aware
routing requires accounting for the interaction
between routing decisions, serving state, and
execution variability.

\section*{Code and Data Availability}

The PressureCache implementation and experimental
configurations are available at \url{https://github.com/srinisvas/pressure-cache-public.git}.

\input{sigconf.bbl}
\end{document}

%% file: figure1_architecture.tex
\begin{figure*}[t]
\centering
\begin{tikzpicture}[
    font=\small,
    block/.style={draw, rounded corners=2pt, align=center,
                  minimum height=9mm, inner sep=4pt, fill=white},
    component/.style={block, font=\footnotesize, minimum height=8mm},
    flow/.style={-{Latex[length=2mm]}, thick},
    telemetry/.style={-{Latex[length=2mm]}, dashed, semithick},
    group/.style={draw, rounded corners=3pt, inner sep=5pt},
]
\node[block, minimum width=43mm] (workload) at (0,0)
    {Workload generator\\[-1pt]\footnotesize Prefix groups and request arrivals};
\node[block, minimum width=60mm, minimum height=15mm]
    (router) at (0,-2.0)
    {\textbf{PressureCache router}\\[-1pt]
     \footnotesize Cache ledger $\cdot$ In-flight load $\cdot$ Pressure gate};
\node[block, minimum width=28mm] (stress) at (-5.25,-2.0)
    {Contention\\generator};
\node[block, minimum width=28mm] (monitor) at (5.25,-2.0)
    {Resource\\monitor};

\foreach \i/\x in {0/-3.0,1/3.0} {
    \node[font=\footnotesize\bfseries] (title\i) at (\x,-3.9)
        {Apptainer instance \i};
    \node[component, minimum width=46mm] (vllm\i) at (\x,-4.6)
        {vLLM: prefill and decoding};
    \node[component, minimum width=22mm] (cpu\i)
        at ([xshift=-12mm,yshift=-10mm]vllm\i.center)
        {CPU set\\10 cores};
    \node[component, minimum width=22mm] (gpu\i)
        at ([xshift=12mm,yshift=-10mm]vllm\i.center)
        {A100 GPU\\KV cache};
    \begin{scope}[on background layer]
        \node[group, fill=black!4, fit=(title\i)(vllm\i)(cpu\i)(gpu\i)]
            (backend\i) {};
    \end{scope}
}

\coordinate (bus) at ([yshift=-6mm]backend1.south);
\coordinate (busright) at (7.0,-6.8);
\coordinate (busleft) at (-7.0,-6.8);
\begin{scope}[on background layer]
    \node[group, dashed, inner sep=9pt,
        fit=(workload)(stress)(router)(monitor)(backend0)(backend1)(busright)(busleft)] (slurm) {};
\end{scope}
\node[anchor=south west, font=\footnotesize] at (slurm.north west)
    {Single Slurm compute node};

\draw[flow] (workload) -- (router);
\draw[flow] ([xshift=-15mm]router.south) -- ++(0,-4mm)
    -| (backend0.north);
\draw[flow] ([xshift=15mm]router.south) -- ++(0,-4mm)
    -| (backend1.north);
\draw[flow] (stress.south) -- ++(0,-5mm) -- ++(-10mm,0)
    |- (cpu0.west);
\draw[telemetry] (monitor.west) -- (router.east);
\draw[dashed, semithick] (backend0.south) |- (bus);
\draw[dashed, semithick] (backend1.south) -- (bus);
\coordinate (turn) at (7.05,-2.0);
\draw[telemetry] (bus) -- (turn |- bus) |- (monitor.east);
\end{tikzpicture}
\caption{PressureCache architecture. Solid arrows show request
flow and contention injection. Dashed arrows show resource and
serving telemetry. Each vLLM instance maintains its own KV cache.}
\label{fig:architecture}
\end{figure*}